\documentclass[aps,twocolumn,pra,tightenlines,floatfix,superscriptaddress]{revtex4-2}
\usepackage[breaklinks=true]{hyperref}
\usepackage{graphicx}
\usepackage[english]{babel}
\usepackage{amsmath}
\usepackage{amssymb}
\usepackage{times}

\begin{document}

\title{Pairing-fluctuation-induced Instability of Fulde-Ferrell Superfluids in Unitary Ultracold Fermi Gases in Three-Dimensional Optical Lattices}

\author{Lin Sun}
\affiliation{Hefei National Laboratory, University of
 Science and Technology of China, Hefei 230088, China}
\affiliation{Shanghai Research Center for Quantum Science and CAS Center for Excellence in Quantum Information and Quantum Physics, 
University of Science and Technology of China, Shanghai 201315, China}

\author{Yuxuan Wu}
\affiliation{Hefei National Research Center for Physical Sciences at the Microscale and School of Physical Sciences, University 
  of Science and Technology of China, Hefei, Anhui 230026, China}
\affiliation{Shanghai Research Center for Quantum Science and CAS Center for Excellence in Quantum Information and Quantum Physics, 
University of Science and Technology of China, Shanghai 201315, China}
\affiliation{Hefei National Laboratory, University of
 Science and Technology of China, Hefei 230088, China}

\author{Chuping Li}
\affiliation{Hefei National Research Center for Physical Sciences at the Microscale and School of Physical Sciences, University 
  of Science and Technology of China, Hefei, Anhui 230026, China}
\affiliation{Shanghai Research Center for Quantum Science and CAS Center for Excellence in Quantum Information and Quantum Physics, 
University of Science and Technology of China, Shanghai 201315, China}
\affiliation{Hefei National Laboratory, University of
 Science and Technology of China, Hefei 230088, China}

\author{Junru Wu}
\affiliation{Hefei National Research Center for Physical Sciences at the Microscale and School of Physical Sciences, University 
  of Science and Technology of China, Hefei, Anhui 230026, China}
\affiliation{Shanghai Research Center for Quantum Science and CAS Center for Excellence in Quantum Information and Quantum Physics, 
University of Science and Technology of China, Shanghai 201315, China}
\affiliation{Hefei National Laboratory, University of
 Science and Technology of China, Hefei 230088, China}

\author{Pengyi Chen}
\affiliation{Hefei National Research Center for Physical Sciences at the Microscale and School of Physical Sciences, University 
  of Science and Technology of China, Hefei, Anhui 230026, China}
\affiliation{Shanghai Research Center for Quantum Science and CAS Center for Excellence in Quantum Information and Quantum Physics, 
University of Science and Technology of China, Shanghai 201315, China}
\affiliation{Hefei National Laboratory, University of
 Science and Technology of China, Hefei 230088, China}

\author{Kaichao Zhang}
\affiliation{School of Emerging Technology, University of Science and Technology of China, Hefei, Anhui 230026, China}
\affiliation{Shanghai Research Center for Quantum Science and CAS Center for Excellence in Quantum Information and Quantum Physics, 
University of Science and Technology of China, Shanghai 201315, China}
\affiliation{Hefei National Laboratory, University of
 Science and Technology of China, Hefei 230088, China}

\author{Dingli Yuan}
\affiliation{Hefei National Research Center for Physical Sciences at the Microscale and School of Physical Sciences, University 
  of Science and Technology of China, Hefei, Anhui 230026, China}
\affiliation{Shanghai Research Center for Quantum Science and CAS Center for Excellence in Quantum Information and Quantum Physics, 
University of Science and Technology of China, Shanghai 201315, China}
\affiliation{Hefei National Laboratory, University of
 Science and Technology of China, Hefei 230088, China}

\author{Qijin Chen}
\email[Corresponding author: ]{qjc@ustc.edu.cn}
\affiliation{Hefei National Research Center for Physical Sciences at the Microscale and School of Physical Sciences, University 
  of Science and Technology of China, Hefei, Anhui 230026, China}
\affiliation{Shanghai Research Center for Quantum Science and CAS Center for Excellence in Quantum Information and Quantum Physics, 
University of Science and Technology of China, Shanghai 201315, China}
\affiliation{Hefei National Laboratory, University of
 Science and Technology of China, Hefei 230088, China}

\date{\today}

\begin{abstract}
  We systematically investigate the stability of one-plane-wave Fulde-Ferrell (FF) superfluid states in unitary ultracold Fermi gases confined to a three-dimensional optical lattice. 
  Our theoretical framework first establishes the FF phase existence regions using a mean-field approach 
  and subsequently evaluates the momentum-space of the Cooper pair dispersion through pairing fluctuation theories. 
  By analyzing symmetry-breaking configurations along the coordinate axis, the face diagonal, and the body diagonal directions, 
  we rigorously demonstrate that pairing fluctuations universally destabilize the single-wavevector assumption. 
  For all nontrivial solutions across the entire existence domain, the Cooper pair dispersion fails to achieve a global energy minimum at the presumed ordering wavevector, 
  indicating a fundamental violation of the generalized Thouless criterion. 
  This universal instability persists across different pairing fluctuation theories including both the $G_0G$ and $GG$ schemes of the $T$-matrix approximation. 
  The underlying periodic geometry imposes a severe energetic penalty on the arbitrary spatial symmetry breaking of the single-plane-wave assumption, 
  forcing the system to structurally reorganize its pairing momentum to recover the discrete crystalline symmetries. 
  Consequently, our analysis conclusively rules out the single-wavevector superfluid phase in optical lattices 
  and definitively indicates a strong tendency for pairing fluctuations to drive the true stable phase toward complex multi-wavevector crystalline orders. 
  These findings potentially explain the scarcity of experimental observations 
  and provide direct guidance for future quantum simulations of exotic pairing mechanisms in ultracold atomic systems. 
\end{abstract}

\maketitle

\section{Introduction}

Ultracold Fermi gases have revolutionized the study of quantum many-body physics by offering a highly tunable platform 
to investigate superfluidity and strongly correlated phenomena in fermionic systems \cite{Chen2005PR,Bloch2008RMP,Giorgini2008RMP}. 
These gases allow experimentalists to manipulate parameters such as interatomic interactions via Feshbach resonances, 
particle density, lattice depth, temperature, and population imbalance with unprecedented control \cite{Chin2010RMP,Bloch2005NP,Kinast2005S,Zwierlein2006S,Partridge2006S}. 
This tunability has facilitated the realization of the crossover from weakly interacting Bardeen-Cooper-Schrieffer (BCS) superfluids 
to tightly bound Bose-Einstein condensates (BECs) of molecular pairs, bridging concepts in condensed matter and atomic physics \cite{Chin2010RMP,Chen2005PR,Chen2024RMP}.
Particularly at unitarity, these systems exhibit universal behavior and serve as ideal platforms for simulating exotic quantum 
states that remain elusive in traditional condensed matter materials \cite{Giorgini2008RMP,Bloch2012NP}.

A hallmark prediction in population-imbalanced Fermi systems is the Fulde-Ferrell-Larkin-Ovchinnikov (FFLO) superfluid state, proposed over half a century ago \cite{FF1964PR,LO1964}. 
In conventional pairing theory, Cooper pairs form with zero center-of-mass momentum and yield a spatially uniform order parameter \cite{Bardeen1957PR}. 
The exotic pairing states arise under significant population imbalance, analogous to a Zeeman field in superconductors. 
The resulting Fermi surface mismatch between majority and minority fermions renders zero-momentum pairing energetically unfavorable, prompting pairs to acquire a finite momentum $\mathbf{q}$. 
This mechanism leads to an inhomogeneous superfluid with a spatially modulated order parameter. 
Theoretical frameworks describe this modulation as a single plane wave $\Delta(\mathbf{r}) = \Delta_0 e^{i\mathbf{q}\cdot\mathbf{r}}$ 
in the Fulde-Ferrell (FF) state \cite{FF1964PR} or a standing wave $\Delta(\mathbf{r}) = \Delta_0 \cos(\mathbf{q}\cdot\mathbf{r})$ in the Larkin-Ovchinnikov (LO) state \cite{LO1964}. 
These finite momentum pairing concepts offer profound insights into systems such as heavy-fermion superconductors, organic superconductors, 
and high-temperature superconductors \cite{Kenzelmann2008S,Lebed2010PRB,Wang2006PRL,Berridge2009PRL,Lee2006RMP}. 
They also illuminate strongly correlated systems like nuclear matter and color superconductivity \cite{Muther2003PRC,Dean2003RMP,Alford2001PRD}. 
Experimental confirmation in condensed matter systems nevertheless remains challenging due to the strict requirements for ultralow temperatures and high-resolution detection to observe spatial modulations directly. 

Ultracold atomic systems provide a promising alternative avenue for studying these spatially varying states due to their exceptional tunability \cite{Yang2005PRL,He2007PRA,Wang2017SR,Radzihovsky2010RoPP,Gubbels2013PR}. 
Optical lattices further enhance this potential by imposing periodic potentials that mimic crystalline structures in solids, 
enabling the exploration of the Fermi-Hubbard model at strong coupling \cite{Liao2010N,Kinnunen2018RoPP}. 
While mean-field approximations readily predict spatially modulated phases across various lattice geometries \cite{Koponen2007PRL,Koponen2008NJP}, 
these foundational theories inherently overlook quantum and thermal fluctuations, which can significantly alter phase stability. 
Recent continuum studies indicate that FFLO superfluids in the three- and two-dimensional continua are intrinsically unstable in the presence of pairing fluctuations \cite{Wang2018PRB}. 
The role of pairing fluctuations in lattice-confined FFLO states remains largely underexplored. 
Addressing this unresolved issue within a discrete lattice framework is essential, as optical lattices introduce intrinsic anisotropy and unique Fermi surface topologies completely absent in the continuum. 
Consequently, it is crucial to determine whether these geometric lattice factors and energy band structures can sufficiently suppress pairing fluctuations to stabilize the FFLO phase.

A unitary Fermi gas confined in a three-dimensional simple cubic optical lattice serves as an ideal platform to explore this stability problem. 
The unitary limit is characterized by a divergent $s$-wave scattering length and represents a regime of strong correlations and universal behavior \cite{Giorgini2008RMP,Ho2004PRL}. 
This highly interacting regime exhibits robust superfluidity with a high critical temperature, 
offering highly favorable conditions for experimentally observing exotic pairing phenomena \cite{Zwierlein2012S,Hofstetter2002PRL}. 
Furthermore, strong interactions at unitarity simultaneously induce significant pairing fluctuations that go beyond the mean-field description \cite{Chen2005PR,Levin2010AoP}. 
This provides an ideal testing ground for investigating the intrinsic stability of finite-momentum pairing. 
Recent studies using the Nozi\`{e}res-Schmitt-Rink approach have demonstrated that introducing a cubic optical lattice 
breaks the continuous rotational symmetry and allows for a finite critical temperature $T_\text{c}$ for FFLO phase transitions \cite{Kawamura2022PRA}. 
While the lattice geometry stabilizes the macroscopic phase transition from the normal state to an FFLO superfluid, 
it leaves the nature of the symmetry-broken state below $T_\text{c}$ entirely undetermined, as multiple equivalent wavevectors along the various highly symmetric directions, 
such as those along the $\pm x$, $\pm y$, and $\pm z$ directions, remain completely degenerate at the phase boundary. 

In this paper, we systematically investigate the stability of one-plane-wave FF states within the superfluid regime for unitary Fermi gases confined to a three-dimensional (3D) cubic optical lattice. 
We initially map out the existence regions using a mean-field approach and subsequently incorporate pairing fluctuations to extract the momentum-space of the Cooper pair dispersion. 
We strictly assess the symmetry-breaking configurations along the coordinate axis (CA), the face diagonal (FD), and the body diagonal (BD) directions. 
Although the CA configuration exhibits the largest parameter region for mean-field solutions, our comprehensive fluctuation analysis reveals a universal instability against pairing fluctuations. 
Regardless of the specific pairing fluctuation theories, the global minimum of the pair energy strictly relocates away from the presumed ordering wavevector 
for all nontrivial FF solutions across the entire existence domain, indicating a fundamental violation of the generalized Thouless criterion. 
Within the $G_0G$ scheme, the FF wavevector $\mathbf{q}$ corresponds only to a local minimum along the CA direction or a saddle point along the FD and BD directions in the Cooper pair dispersion. 
However, upon introducing the $GG$ scheme, the exact point $\mathbf{q}$ universally loses its strict local minimum or saddle point topology. 
By validating these findings using different $T$-matrix approximation schemes, we confirm that the fundamental mechanism of single-wavevector condensation is completely destroyed by the presence of pairing fluctuations. 
This establishes a robust ``no-go'' theorem for the FF state in 3D optical lattices. 
The discrete lattice symmetry that enables a finite critical temperature concomitantly drives the condensed system to seek lower-energy configurations in other highly symmetric directions. 
The system energetically penalizes the breaking of spatial symmetry inherent to the single-plane-wave ansatz and strongly favors a multimode condensation to restore the discrete point group symmetry. 
Consequently, the system exhibits a strong tendency to stabilize into multi-wavevector configurations such as the LO standing-wave state.
These theoretical insights provide a rigorous foundation for understanding strongly correlated pairing physics in optical lattices and offer direct guidance for future quantum simulation experiments.

\section{Theoretical Formalism}

We consider a two-component, equal-mass ultracold Fermi gas in a three-dimensional optical lattice (3DOL) with an on-site attractive interaction $U < 0$. 
Within the one-band tight-binding approximation, the non-interacting fermion dispersion is $\xi_{\mathbf{k},\sigma} = 2t(3 - \cos k_x - \cos k_y - \cos k_z) - \mu_\sigma$, 
where $\mathbf{k}$ is restricted to the first Brillouin zone ($|k_i| \leq \pi/d$, $i = x, y, z$), 
$t$ represents the hopping integral, and $\mu_\sigma$ stands for the chemical potential for pseudospin $\sigma = \uparrow, \downarrow$. 
The population imbalance is defined as $\eta = (n_\uparrow - n_\downarrow)/(n_\uparrow + n_\downarrow)$, where $n_\sigma$ signifies the fermion density for spin $\sigma$. 
We focus on the unitary limit, where the interaction strength corresponds to the threshold for a zero-binding-energy two-body state, $U_\text{c} \approx -7.914 t$~\cite{Chen2012PRA}, mimicking unitarity in three-dimensional free space. 
Although this limit features a large pairing gap, the Fermi surface mismatch induced by population imbalance energetically favors finite-momentum pairing. 

To investigate the one-plane-wave FF state, we employ a mean-field framework \cite{Wang2017SR,Wang2018PRB}. 
Within this framework, fermions with momenta $\mathbf{k}$ and $\mathbf{q} - \mathbf{k}$ form Cooper pairs carrying a total center-of-mass momentum $\mathbf{q}$ 
that aligns with the direction of spontaneous symmetry breaking. 
Under the cubic symmetry of the 3DOL, the wavevector $\mathbf{q}$ may align along the CA direction 
with $\mathbf{q} = (q, 0, 0)$, the FD direction with $\mathbf{q} = (q, q, 0)$, or the BD direction with $\mathbf{q} = (q, q, q)$. 
We utilize natural units ($\hbar = k_\text{B} = 1$), set the volume to unity ($V = 1$), and adopt the four-vector notation $K \equiv (\mathbf{k}, i\omega_n)$, $P \equiv (\mathbf{p}, i\Omega_l)$, and $\sum_K \equiv T \sum_n \sum_{\mathbf{k}}$, 
where $\omega_n$ and $\Omega_l$ denote odd and even Matsubara frequencies, respectively.

The mean-field self-energy takes the standard BCS form \cite{Chen2005PR,Wang2018PRB}, $\Sigma_{\sigma}(K) = -\Delta^2 G_{0\bar{\sigma}}(Q - K)$, 
where $Q \equiv (0, \mathbf{q})$ and the non-interacting Green's function is $G^{-1}_{0\sigma}(K) = i\omega_n - \xi_{\mathbf{k},\sigma}$, 
with $\bar{\sigma}$ designating the opposite spin of $\sigma$. Solving the Dyson equation yields the full Green's functions, 
\begin{subequations}
\begin{eqnarray}
    G_{\uparrow}(K) &=& \frac{u_{\mathbf{k}}^2}{i\omega_n - E_{\mathbf{k},\uparrow}} + \frac{v_{\mathbf{k}}^2}{i\omega_n + E_{\mathbf{k},\downarrow}}\,, \\
    G_{\downarrow}(K) &=& \frac{u_{\mathbf{q-k}}^2}{i\omega_n - E_{\mathbf{q-k},\downarrow}} + \frac{v_{\mathbf{q-k}}^2}{i\omega_n + E_{\mathbf{q-k},\uparrow}}\,.
\end{eqnarray}
\end{subequations}
Here, the coherence factors are defined as $u_{\mathbf{k}}^2 = (1 + \xi_{\mathbf{kq}}/E_{\mathbf{kq}})/2$ and $v_{\mathbf{k}}^2 = (1 - \xi_{\mathbf{kq}}/E_{\mathbf{kq}})/2$. 
The quasiparticle dispersions are $E_{\mathbf{k},\uparrow} = E_{\mathbf{kq}} + \zeta_{\mathbf{kq}}$ and $E_{\mathbf{k},\downarrow} = E_{\mathbf{kq}} - \zeta_{\mathbf{kq}}$, 
with $E_{\mathbf{kq}} = \sqrt{\xi_{\mathbf{kq}}^2 + \Delta^2}$, $\xi_{\mathbf{kq}} = (\xi_{\mathbf{k},\uparrow} + \xi_{\mathbf{q}-\mathbf{k},\downarrow})/2$, 
and $\zeta_{\mathbf{kq}} = (\xi_{\mathbf{k},\uparrow} - \xi_{\mathbf{q}-\mathbf{k},\downarrow})/2$. 
A nonzero $\zeta_{\mathbf{kq}}$ indicates a feasibly gapless quasiparticle spectrum~\cite{Wang2018PRB}. 

For the FF state characterized by pairs condensing at $\mathbf{q} \neq 0$, the generalized Thouless criterion requires $t^{-1}_\text{pg}(0,\mathbf{q}) = U^{-1} + \chi(0,\mathbf{q}) = 0$, 
where $t_\text{pg}(P)$ represents the $T$-matrix. The spin-symmetrized pair susceptibility is 
\begin{equation}
  \chi(P) = \sum_{K,\sigma} [G_{0\sigma}(P-K) G_{\bar{\sigma}}(K)]/2\,.
  \label{eq:Chi}
\end{equation}
This criterion explicitly leads to the gap equation, 
\begin{equation}
  0 = \frac{1}{U} + \sum_{\mathbf{k}} \left[ \frac{1 - 2\bar{f}(E_{\mathbf{kq}})}{2E_{\mathbf{kq}}} \right]\,,
  \label{eq:FFgap}
\end{equation}
where $\bar{f}(x) = [f(x + \zeta_{\mathbf{kq}}) + f(x - \zeta_{\mathbf{kq}})]/2$ and $f(x)$ denotes the Fermi distribution function. 
Furthermore, the particle number constraint $n_{\sigma} = \sum_{K} G_{\sigma}(K)$ generates the following coupled equations, 
\begin{eqnarray}
  n &=& \sum_{\mathbf{k}} \left[ \left(1 - \frac{\xi_{\mathbf{kq}}}{E_{\mathbf{kq}}}\right) + 2\bar{f}(E_{\mathbf{kq}}) \frac{\xi_{\mathbf{kq}}}{E_{\mathbf{kq}}} \right]\,, 
  \label{eq:FFneqa} \\
  \eta n &=& \sum_{\mathbf{k}} \left[ f(E_{\mathbf{k},\uparrow}) - f(E_{\mathbf{k},\downarrow}) \right]\,.
  \label{eq:FFneqb}
\end{eqnarray}
These equations jointly determine the total density $n = n_{\uparrow} + n_{\downarrow}$ and the population imbalance $\eta \equiv (n_{\uparrow} - n_{\downarrow})/n$.

The thermodynamic potential $\Omega_\text{S}$ is given by $\Omega_\text{S}=-\frac{\Delta^{2}}{U} + \sum_{\mathbf{k}}(\xi_{\mathbf{kq}} -E_{\mathbf{kq}})-T\sum_{\mathbf{k},\sigma}\ln(1+e^{-E_{\mathbf{kq},\sigma}/T})$. 
Minimizing the thermodynamic potential with respect to the wavevector ($\frac{\partial\Omega_{S}}{\partial\mathbf{q}}=0$), 
or equivalently enforcing the condition $\frac{\partial \chi(0,\mathbf{p})}{\partial \mathbf{p}}|_{\mathbf{p}=\mathbf{q}} = 0$~\cite{He2007PRA,Wang2017SR,Wang2018PRB}, 
establishes the stationary equation for the wavevector, 
\begin{equation}
  0 = \sum_{\mathbf{k}} \left[ (n_{\mathbf{kq}}\!+\!\delta n_{\mathbf{kq}}) \frac{\partial \xi_{\mathbf{k}\uparrow}}{\partial \mathbf{k}} + (n_{\mathbf{kq}}\!-\!\delta n_{\mathbf{kq}}) \frac{\partial \xi_{\mathbf{q-k}\downarrow}}{\partial \mathbf{q}} \right]\,.
  \label{eq:FFq}
\end{equation}
Here, $n_{\mathbf{kq}}$ and $\delta n_{\mathbf{kq}}$ represent the summands in Eqs.~(\ref{eq:FFneqa}) and (\ref{eq:FFneqb}), respectively. 

Equations (\ref{eq:FFgap}) through (\ref{eq:FFq}) form a self-consistent closed set for determining the mean-field solution of the one-plane-wave FF state. 
By solving this closed set, one obtains $(\mu_\uparrow, \mu_\downarrow, T_\text{c}, \mathbf{q})$ at the phase boundary $\Delta = 0$, 
or $(\mu_\uparrow, \mu_\downarrow, \Delta, \mathbf{q})$ within the superfluid phase $T < T_\text{c}$. 
Setting $\mathbf{q} = 0$ recovers the conventional Sarma superfluid state, while a wavevector magnitude of $q = \pi$ yields a trivial solution that automatically satisfies Eq.~(\ref{eq:FFq}) 
along the corresponding lattice dimension. Consequently, we strictly restrict our analysis to the nontrivial regime $0 < q < \pi$. 

While the mean-field approach establishes the existence regions of the FF solutions and allows for the construction of a phase diagram through the comparison of 
mean-field thermodynamic potentials, it inherently overestimates stability by neglecting the profound role of pairing fluctuations, serving as a baseline for analysis. 
To unambiguously assess the stability of the system, it becomes necessary to extend the theoretical framework to include these fluctuations. 
We employ the pairing fluctuation theory based on the $G_0G$ $T$-matrix approximation, which essentially is consistent with the mean-field approach. 
This theory has successfully explained the pseudogap phenomenon in high-temperature superconductors~\cite{Chen1998PRL} 
and has been widely extended to the BCS-BEC crossover in ultracold Fermi gases~\cite{Chen2005PR}, 
accommodating both population imbalances~\cite{Chien2006PRL,Chen2007PRB} and mass imbalances~\cite{Guo2009PRA,Wang2013PRA}. 
Within this framework, the gap and particle number equations retain the standard BCS form below $T_\text{c}$~\cite{Chen1998PRL,Wang2018PRB}. 

To extract the general Cooper pair dispersion for non-condensed pair excitations, 
we perform a Taylor expansion on the inverse $T$-matrix on the real frequency axis after analytical continuation. 
The expansion $t_\text{pg}^{-1}(\Omega,\mathbf{p}) \approx a_0 (\Omega - \Omega_\mathbf{p} + \mu_\text{p})$ explicitly yields the pair dispersion
\begin{equation}
  \Omega_\mathbf{p} = -[\chi(0,\mathbf{p}) - \chi(0,\mathbf{q})]/a_0\,.
  \label{eq:Omega}
\end{equation}
In this expression, the pair susceptibility $\chi(P)$ maintains the identical form presented in Eq.~(\ref{eq:Chi}). 
The effective pair chemical potential is defined as $\mu_\text{p} = t_\text{pg}^{-1}(0, \mathbf{q})/a_0$ 
and strictly satisfies $\mu_\text{p} = 0$ for $T \leq T_\text{c}$ to ensure gapless pair excitations. 
The expansion coefficient $a_0$ is derived directly from the expansion. 
This extracted dispersion provides a stringent stability criterion for any mean-field solution characterized by a wavevector $\mathbf{q}$. 
A mathematically necessary condition for stability requires $\Omega_\mathbf{p}$ to exhibit a rigorous global minimum precisely at $\mathbf{p}=\mathbf{q}$. 
If the calculated $\Omega_\mathbf{p}$ achieves a lower-energy value at any momentum $\mathbf{p} \neq \mathbf{q}$, 
it signifies that the FF state is, at best, a metastable point in the fluctuation landscape and is susceptible to decay into other configurations. 
Such a global shift of the energy minimum explicitly violates the generalized Thouless criterion 
and confirms that pairing fluctuations definitively destabilize the single-wavevector FF state.

\section{Numerical Results and Discussions}

\begin{figure}
  \centering
  \includegraphics[clip,width=3.4in]{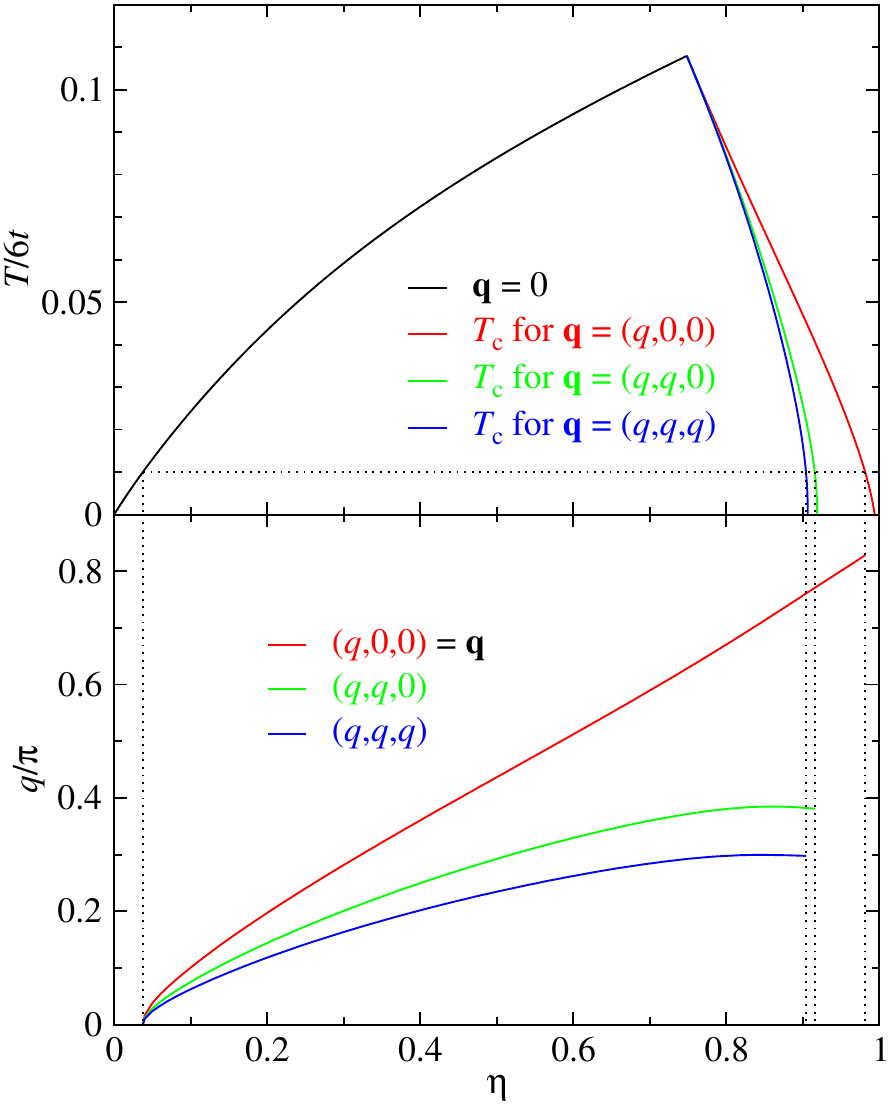}
  \caption{(a) Existence regions of the mean-field FF state in the $T-\eta$ plane at unitarity for $n = 0.2$. 
  The black line marks the boundary where $\mathbf{q} = 0$. 
  The colored lines represent $T_\text{c}$ where $\Delta$ vanishes for the CA (red), FD (green), and BD (blue) directions, respectively. 
  The enclosed parameter spaces indicate where nontrivial FF solutions theoretically emerge at the mean-field level. 
  Although different spatial directions compete energetically within these regions, 
  our subsequent fluctuation analysis reveals that all such solutions are intrinsically unstable. 
  (b) Wavevector component $q$ as a function of $\eta$ at $n = 0.2$ and $T/6t = 0.01$. 
  The red, green, and blue lines denote symmetry breaking along the CA, FD, and BD directions, respectively. 
  These curves terminate exactly at the phase boundary where $\Delta = 0$, beyond which the FF state ceases to exist. }
  \label{fig:Fig1}
\end{figure}

Figure \ref{fig:Fig1} maps the parameter space supporting mean-field FF solutions and illustrates the corresponding wavevector behavior for unitary Fermi gases in a 3DOL. 
We specifically focus on the interplay between the population imbalance $\eta$ and the temperature $T$ across three spontaneous symmetry-breaking directions. 
These directions encompass the CA with $\mathbf{q} = (q, 0, 0)$, the FD with $\mathbf{q} = (q, q, 0)$, and the BD with $\mathbf{q} = (q, q, q)$. 
Panel (a) presents the existence domains for the mean-field FF solutions in the $T-\eta$ plane at a filling factor of $n = 0.2$. 
The black line denotes the threshold boundary where the FF wavevector strictly equals zero ($\mathbf{q} = 0$). 
The red, green, and blue curves trace the critical temperature $T_\text{c}$ where the pairing gap $\Delta$ vanishes for the CA, FD, and BD directions, respectively. 
The regions enclosed by these boundaries define where the finite-momentum pairing ansatz remains mathematically viable. 
The CA direction exhibits the most expansive parameter region and sustains finite-momentum pairing over a broader range of $\eta$, 
whereas the BD direction possesses the most restricted domain. 
This pronounced anisotropy originates directly from the underlying lattice band structure, 
as the CA direction preferentially occupies lower-energy paths within the Brillouin zone. 
Conversely, symmetry breaking along the BD direction intrinsically involves higher-momentum states, 
thereby incurring a substantial energetic cost that limits the parameter region of the FF state. 
Panel (b) depicts the evolution of the wavevector component $q$ as a function of $\eta$ at $n = 0.2$ and a low temperature of $T/6t = 0.01$. 
The red, green, and blue lines denote the wavevector magnitudes for the CA, FD, and BD configurations, respectively. 
At this specific low temperature, the FF state survives only within a limited window of $\eta$. 
Each curve strictly terminates at a maximum critical imbalance $\eta_\text{max}$ where $\Delta$ drops to zero. 
The CA direction yields the largest $\eta_\text{max}$ and corroborates its energetic advantage at the mean-field level.

Determining the absolute thermodynamically stable state at the mean-field level for a specific imbalance and temperature requires a detailed comparison of 
the thermodynamic potentials $\Omega_\text{S}$ of these distinct directional FF states against competing phase-separated phases. 
Although phase separation typically represents the energetically favorable configuration in the low-imbalance regime~\cite{He2007PRA,Wang2018PRB}, 
defining exact mean-field phase boundaries remains a secondary objective in light of our central findings. 
Since the mean-field approach inherently overestimates the stability of the FF phase by neglecting pairing fluctuations, 
our primary focus remains entirely on testing the intrinsic stability of these FF solutions wherever they exist. 
We explicitly address this fluctuation-induced instability in the subsequent sections to provide reliable theoretical guidance 
for future experimental detections of finite-momentum pairing in optical lattices. 

\begin{figure*}
  \centering
  \includegraphics[clip,width=7in]{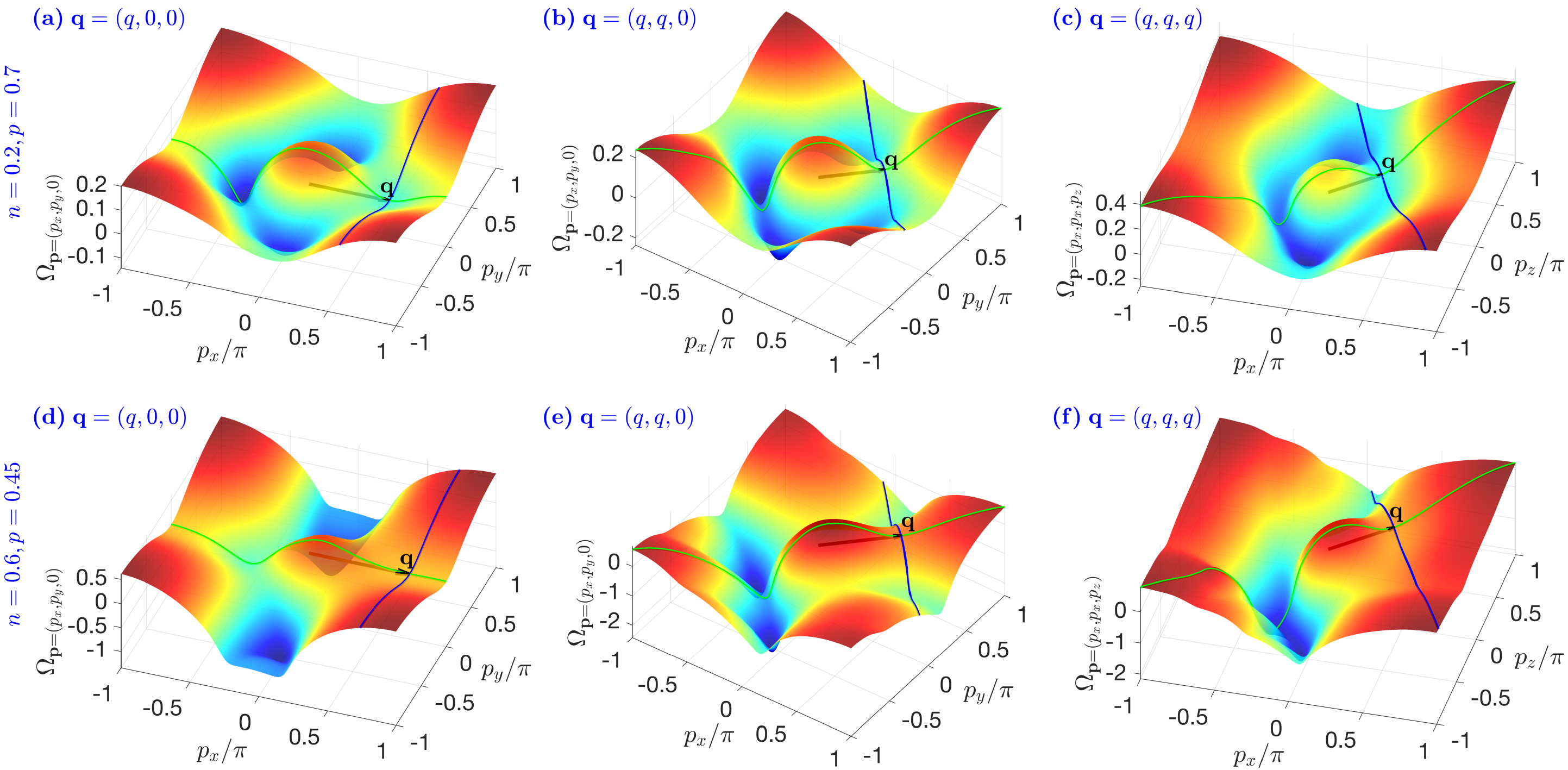}
  \caption{Typical of $\Omega_{\mathbf{p}}$ at unitarity calculated within the $G_0G$ $T$-matrix scheme. 
  The top row, panels (a)-(c), and bottom row, panels (d)-(f), correspond to filling factors $n = 0.2$ and $n = 0.6$ at $T/6t = 0.01$ with imbalances $\eta = 0.7$ and $\eta = 0.45$, respectively. 
  These panels illustrate symmetry breaking along the CA, FD, and BD directions. 
  Specifically, panels (a, d) and (b, e) depict the dispersions in the $(p_x, p_y)$ plane, 
  whereas panels (c, f) display the BD case in the $(p_x, p_z)$ plane under the constraint $p_x = p_y$. 
  Black arrows indicate the position of $\mathbf{q}$. 
  The global minima of $\Omega_{\mathbf{p}}$ consistently reside away from $\mathbf{q}$, 
  thereby indicating the instability of the FF state in both low- and high-filling regimes. 
  Green and blue curves trace $\Omega_{\mathbf{p}}$ along and perpendicular to the direction of $\mathbf{q}$, respectively.}
  \label{fig:Fig2}
\end{figure*}

To assess the stability of FF states against pairing fluctuations, we analyze the Cooper pair dispersion $\Omega_{\mathbf{p}}$ extracted from the pairing fluctuation theory \cite{Chen2005PR}. 
The stability of these states inherently depends on whether $\Omega_{\mathbf{p}}$ defined in Eq.~(\ref{eq:Omega}) achieves a global minimum precisely at the mean-field wavevector $\mathbf{q}$. 
If the dispersion exhibits a lower energy at any alternative momentum $\mathbf{p} \neq \mathbf{q}$, the one-plane-wave FF state becomes unstable. 
This instability feasibly favors competing pairing configurations such as multi-wavevector states or LO standing-wave states. 

While Figure \ref{fig:Fig1} illustrates the existence domains of mean-field solutions for a low-filling factor ($n = 0.2$), 
verifying whether strong lattice effects at higher densities alter this stability analysis remains crucial. 
We choose a filling factor of $n=0.6$ to investigate these lattice effects. 
Although distinct from the half-filling limit, this specific filling is sufficiently high to manifest significant deviations from the spherical Fermi surface characteristic of the continuum limit. 
This selection allows us to explicitly probe the intricate interplay between lattice anisotropy and pairing stability, 
verifying whether the fluctuation-induced instability persists when the discrete lattice geometry heavily modifies the band structure.

To this end, we calculate the Cooper pair dispersion for both the representative low-filling case and the high-filling case to provide a comprehensive stability map. 
Figure \ref{fig:Fig2} displays $\Omega_{\mathbf{p}}$ for FF states along the CA, FD, and BD symmetry-breaking directions at the unitary limit. 
We systematically compare the low-filling case ($n = 0.2$) depicted in the top row (panels (a) through (c) with $\eta = 0.7$) 
with the high-filling case ($n = 0.6$) in the bottom row (panels (d) through (f) $\eta = 0.45$) at $T/6t = 0.01$. 
The CA and FD cases are visualized within the $(p_x, p_y)$ plane, whereas the BD case is displayed in the $(p_x, p_z)$ plane under the spatial constraint $p_x = p_y$. 
To precisely benchmark the fluctuation effects, each panel explicitly marks the mean-field ordering wavevector $\mathbf{q}$ with a black arrow. 
The one-dimensional energy profiles parallel and perpendicular to this mean-field vector are further highlighted by green and blue curves, respectively. 
Within the $G_0G$ framework, $\Omega_{\mathbf{p}}$ strictly equals zero at $\mathbf{q}$ and naturally satisfies the gap equation. 
However, the global energy profiles reveal a fundamental instability persisting across all symmetry-breaking directions. 
This observation provides a critical perspective on the role of lattice geometry in stabilizing FFLO states. 
In the 3D continuum, the system possesses full rotational symmetry, leading to an infinite degeneracy of the FFLO wavevector along a spherical shell. 
Previous studies have demonstrated that this continuous degeneracy definitively destroys the FFLO superfluidity \cite{Wang2018PRB}. 
Introducing an optical lattice reduces this continuous symmetry to a discrete point group symmetry, a geometric constraint shown to allow for a finite $T_\text{c}$ for FFLO phase transitions \cite{Kawamura2022PRA}. 
Nevertheless, our results in Fig.~\ref{fig:Fig2} demonstrate that while lattice anisotropy facilitates the emergence of the FFLO phase transition, 
it absolutely does not guarantee the stability of a one-plane-wave FF state below $T_\text{c}$.

The detailed topological features of $\Omega_{\mathbf{p}}$ elucidate the precise failure mechanism of the single-wavevector ansatz. 
For the CA direction shown in panels (a) and (d), $\Omega_{\mathbf{p}}$ exhibits a local minimum at $\mathbf{q}$ along both parallel and perpendicular energy profiles. 
The precise location of the true global energy minimum strongly depends on the filling factor. 
In the low-filling case with $n=0.2$, the absolute minimum shifts entirely to the opposite direction. 
Conversely, in the high-filling case with $n=0.6$, the global minima migrate into the perpendicular domains. 
These perpendicular domains emerge symmetrically with respect to $\mathbf{q}$, a spatial feature that directly justifies our geometric terminology. 
This complex landscape proves that alternative momenta can host more energetically favorable pairing states. 
The discrete lattice symmetry essentially drives the system to seek lower-energy scattering configurations, conceivably inducing a superposition of order parameters with multiple momentum modes. 
For the FD direction detailed in panels (b) and (e), the point $\mathbf{q}$ acts strictly as a saddle point rather than a local minimum. 
The dispersion displays a local minimum parallel to $\mathbf{q}$ alongside a local maximum in the perpendicular direction. 
Although a distinct saddle point exists in the opposite direction, the absolute global minima reside within the perpendicular domains among four discrete local minima. 
Similar to the CA configuration, these perpendicular domains maintain a strict geometric symmetry with respect to $\mathbf{q}$ while typically residing away from the high symmetry axes. 
This saddle point topology firmly establishes the instability of the single-wavevector assumption. 
The BD direction analyzed in panels (c) and (f) similarly reveals a saddle point topology at $\mathbf{q}$. 
The energy profile again shows a local minimum along $\mathbf{q}$ and a local maximum perpendicular to it. 
Although the restricted plotting plane $p_x = p_y$ limits the visualization of the exact global minimum in the full 3D momentum space, 
the saddle point curvature definitively precludes $\mathbf{q}$ from being the global energy minimum. 

Comparing the low- and high-filling regimes further confirms the robustness of this instability. 
As the filling factor increases to $n=0.6$, the Fermi surface undergoes significant deformation and the lattice anisotropy becomes exceptionally pronounced. 
This enhancement of lattice effects provides no stabilization for the FF state. 
The energy minima corresponding to the deep blue regions consistently shift away from the mean-field wavevectors marked by black arrows in the high-filling cases. 
This shifting confirms that the pairing-fluctuation-induced instability represents an intrinsic property of the lattice system. 
The system overcomes the infinite degeneracy of the continuum only to encounter a discrete degeneracy that still prevents single-mode condensation. 
Consequently, the one-plane-wave FF state remains a metastable configuration highly likely to decay into a multi-wavevector state or a standing-wave LO state to fully satisfy the discrete symmetry of the optical lattice.

\begin{figure*}
  \centering
  \includegraphics[clip,width=7in]{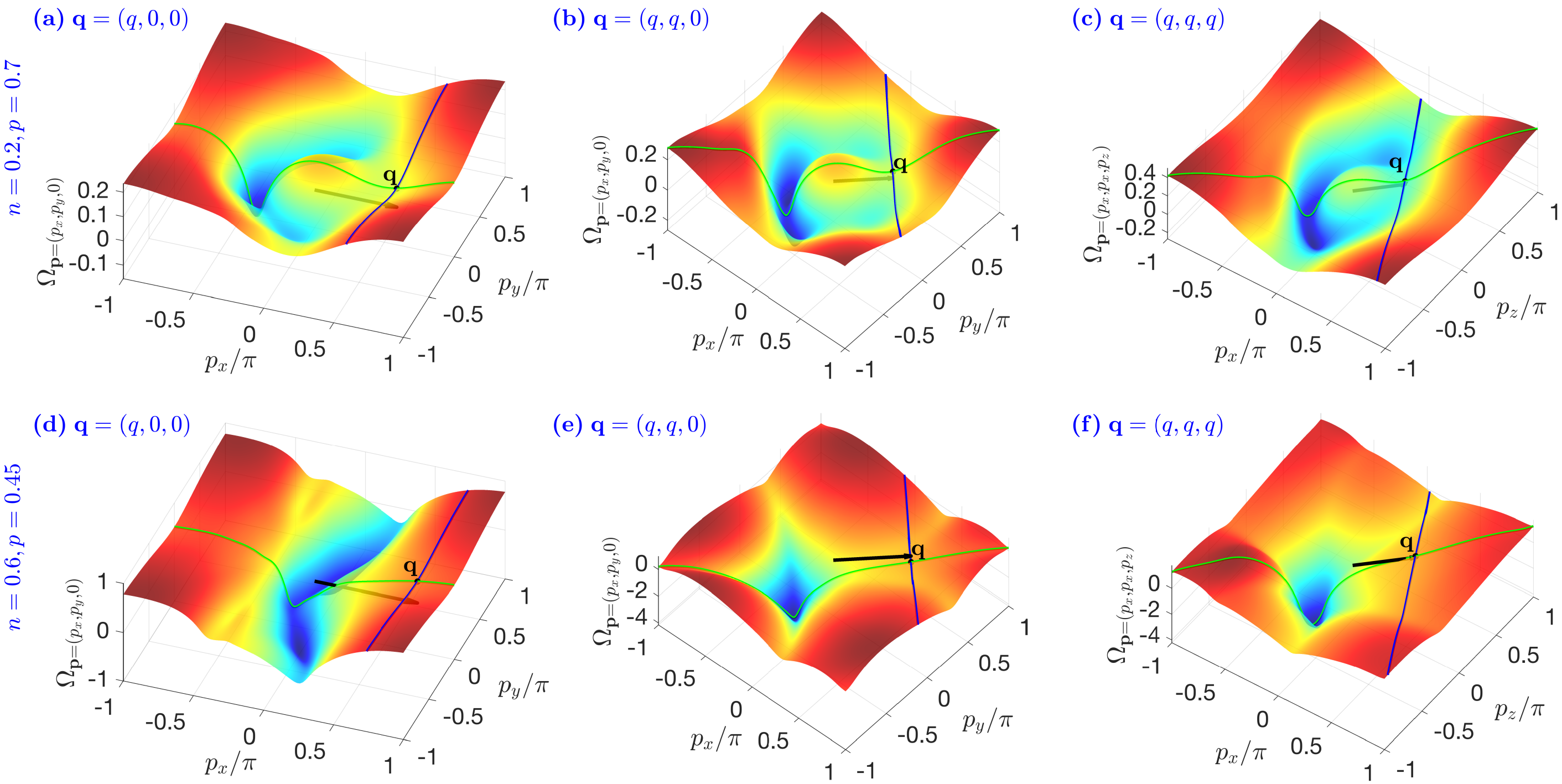}
  \caption{Typical $\Omega_{\mathbf{p}}$ at unitarity evaluated within the $GG$ $T$-matrix scheme. 
  The panel layout, spatial directions, and thermodynamic parameters are identical to those presented in Fig.~\ref{fig:Fig2}. 
  Black arrows indicate the position of $\mathbf{q}$, alongside green and blue curves tracing the parallel and perpendicular energy profiles respectively. 
  Although the self-energy corrections inherent to the $GG$ framework cause the energy at $\mathbf{q}$ to deviate from zero, 
  the absolute global minima persistently locate away from the mean-field prediction across all configurations. 
  This universal deviation verifies the robustness of the pairing-fluctuation-induced instability across different $T$-matrix approximations.}
  \label{fig:Fig3}
\end{figure*}

To verify the universality of the instability induced by pairing fluctuations across different $T$-matrix approximations, 
we further analyze the Cooper pair dispersion $\Omega_{\mathbf{p}}$ using the $GG$ scheme \cite{Haussmann1994PRB,Haussmann1993ZPB}. 
This approach is widely used in BCS-BEC crossover studies and employs interacting Green's functions within the pair susceptibility. 
The susceptibility is defined as $\chi_{GG}(P) = \sum_{K} [G_{\uparrow}(P-K) G_{\downarrow}(K) + G_{\downarrow}(P-K) G_{\uparrow}(K)]/2$. 
Similar to the $G_0G$ scheme, the Cooper pair dispersion is obtained via a Taylor expansion of the inverse $T$-matrix, yielding $\Omega_\mathbf{p} = -[1/U + \chi_{GG}(0,\mathbf{p})]/a_0$. 
Because the expansion coefficient $a_0$ differs numerically between the two theoretical schemes, 
$\Omega_{\mathbf{p}}$ in the $GG$ scheme is normalized using the $a_0$ derived from the $G_0G$ scheme to unify the numerical scale and ensure a consistent quantitative comparison. 

Figure \ref{fig:Fig3} maps the Cooper pair dispersion at unitarity, extracted from the $GG$ scheme for FF states along the CA, FD, and BD symmetry-breaking directions under the same physical parameters as those in Fig.~\ref{fig:Fig2}. 
We again systematically compare the low-filling case ($n = 0.2$, $\eta = 0.7$) depicted in the top row with the high-filling case ($n = 0.6$, $\eta = 0.45$) in the bottom row at $T/6t = 0.01$. 
These panels visualize the CA and FD configurations within the $(p_x, p_y)$ plane and project the BD configuration onto the $(p_x, p_z)$ plane under the constraint $p_x = p_y$. 
To establish a geometric reference, a black arrow indicates $\mathbf{q}$ in each panel, while green and blue curves trace the one-dimensional energy profiles parallel and perpendicular to $\mathbf{q}$, respectively. 
Upon introducing the $GG$ scheme, particle self-energy corrections cause the formulation to lose self-consistency with the BCS mean-field gap equation. 
Consequently, the value of $\Omega_{\mathbf{p}}$ at $\mathbf{q}$ explicitly deviates from zero. 
The location $\mathbf{q}$ generally loses the strict local minimum or saddle point characteristic observed previously in the $G_0G$ calculations. 
Despite these subtle changes in the local geometric shape, the global energy landscape confirms a robust instability that remains independent of the specific $T$-matrix approximation. 

Tracing these topological features across different filling factors clarifies the precise failure mechanism of the single-wavevector ansatz. 
For the low-filling case with $n=0.2$, the overall energy landscapes broadly resemble the $G_0G$ results, 
although the strict local extrema undergo subtle deformations and shift to slightly offset positions near $\mathbf{q}$. 
Despite this local smearing near the mean-field wavevector, the position of the global minima definitively drives the instability. 
For the CA direction, the absolute global minimum locates entirely opposite to the ordering wavevector. 
For the FD direction, four local minima reside in the symmetric perpendicular domains, and two of these capture the true global minima of the system. 
For the BD configuration projected in the $p_x = p_y$ plane, the global minimum similarly avoids the vicinity of $\mathbf{q}$. 
The high-filling case with $n=0.6$ exhibits a more drastic topological departure from the low-filling case. 
Neither $\mathbf{q}$ nor its immediate vicinity sustains a local minimum or a saddle point for the CA, FD, and BD directions. 
For the CA direction, the global energy minima migrate directly into the perpendicular domains. 
Conversely, the FD configuration sees its absolute global minimum relocate entirely to the opposite direction. 
The BD configuration follows a similar trend within the restricted $p_x = p_y$ plane, guaranteeing that the true global minimum fundamentally avoids the mean-field prediction. 

\begin{figure*}
  \centering
  \includegraphics[clip,width=7in]{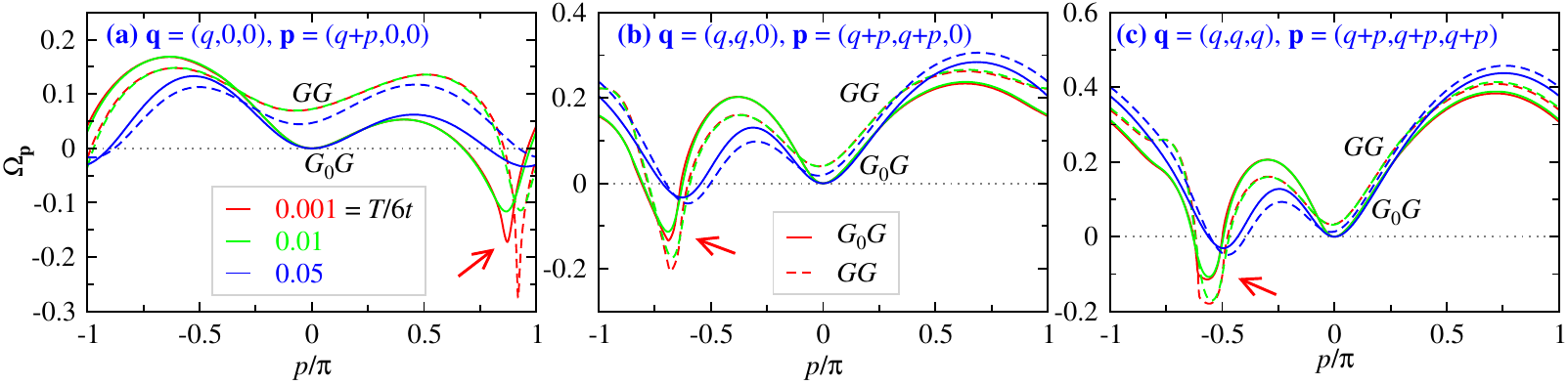}
  \caption{Temperature evolution of $\Omega_{\mathbf{p}}$ extracted along the parallel ordering wavevector direction. 
  Panels (a), (b), and (c) correspond to symmetry breaking along the CA, FD, and BD directions, respectively, at unitarity with $n = 0.2$ and $\eta = 0.75$. 
  The horizontal axis denotes the relative momentum $p$ where the origin is explicitly shifted to $\mathbf{q}$. 
  Solid curves and dashed curves represent calculations from the $G_0G$ and $GG$ schemes, respectively. 
  Red arrows mark the deepest energy minimum along this specific one-dimensional momentum cut. 
  This minimum persistently locates in the opposite direction from $\mathbf{q}$ across all calculated temperatures.}
  \label{fig:Fig4}
\end{figure*}

We now examine how thermal fluctuations influence the instability of the one-plane-wave FF state. 
Figure \ref{fig:Fig4} illustrates the temperature evolution of the Cooper pair dispersion $\Omega_{\mathbf{p}}$ evaluated strictly along the parallel 
wavevector direction for the CA, FD, and BD configurations at the unitary limit, with $n = 0.2$, $\eta = 0.75$, and $T/6t$ varying from $0.001$ to $0.05$. 
These one-dimensional energy profiles directly correspond to the green curves previously defined in Figs.~\ref{fig:Fig2} and \ref{fig:Fig3}, with the momentum coordinate origin explicitly shifted to $\mathbf{q}$. 
Solid and dashed curves represent the $G_0G$ and $GG$ results, respectively, to facilitate a direct theoretical comparison. 

These restricted one-dimensional profiles unequivocally demonstrate the inevitable existence of a deeper energy dip strictly along the parallel axis. 
Within the $G_0G$ framework, $\Omega_{\mathbf{p}}$ exhibits a local minimum exactly at the origin where the dispersion precisely equals zero. 
When employing the $GG$ scheme, the lack of self-consistency with the mean-field BCS gap equation forces the value of $\Omega_{\mathbf{p}}$ 
at the origin to deviate from zero, causing the local minimum to shift subtly to the immediate vicinity of $\mathbf{q}$. 
As the temperature increases, thermal fluctuations visibly flatten the overall momentum dependence of the pair dispersion. 
This thermal effect progressively reduces the depth and prominence of the local topological features near the origin. 
Despite this pronounced thermal flattening effect, the fundamental instability remains perfectly robust. 
In all panels, the deepest energy minimum along this parallel cut, indicated by the red arrows, persistently occurs at a momentum coordinate located in the opposite direction from $\mathbf{q}$. 
Although this restricted one-dimensional cut may not capture the absolute global minimum of the entire 3D momentum space, 
the robust emergence of a lower-energy point at $\mathbf{p} \neq \mathbf{q}$ across all temperatures and $T$-matrix schemes definitively proves the topological instability of the mean-field assumption. 
Additional numerical evaluations verify that this phenomenon of the deepest energy dip persistently deviating from $\mathbf{q}$ during temperature evolution occurs equally in high-filling factor regimes. 
This thermal analysis further consolidates the conclusion that the pairing-fluctuation-induced instability spans a remarkably broad range of physical parameters.

Whether adjusting the filling factor, employing different $T$-matrix approximation schemes, or varying the thermal fluctuations, 
the universal shift of the pair energy minimum away from the mean-field wavevector $\mathbf{q}$ represents a fundamental physical inconsistency of the one-plane-wave FF state in the presence of fluctuations. 
Mathematically, this deviation indicates a strict violation of the generalized Thouless criterion for stability against pairing fluctuations. 
Physically, this instability is intrinsically tied to the discrete lattice geometry. 
The mean-field ansatz rigidly restricts the system to an arbitrarily chosen single wavevector. 
However, within a periodic potential, such finite-momentum pairing generates a strongly wavevector-dependent effective mass for the Cooper pairs. 
This kinetic consequence magnifies the physical incompatibility between the single-plane-wave assumption and the discrete lattice geometry, 
effectively dragging the energy minimum away from the fragile mean-field prediction. 

The directional nature of this instability reveals a profound connection between the pairing energy landscape and the underlying lattice geometry. 
As demonstrated in both theoretical schemes, the global energy minimum consistently relocates to a momentum region either strictly perpendicular or entirely opposite to the mean-field ordering wavevector. 
The topological degradation of $\mathbf{q}$ indicates that the one-plane-wave FF ansatz breaks the symmetry in an energetically penalized manner. 
The system effectively favors a structural reorganization of pairing momentum to restore the spatial point group symmetry lost by the arbitrary choice of a single $\mathbf{q}$. 
This geometric imperative strongly dictates that a coherent superposition of multiple plane waves remains necessary to stabilize the system. 
Such multi-wavevector configurations naturally include the LO standing-wave state involving $\mathbf{q}$ and $-\mathbf{q}$ alongside more complex crystalline orders supporting multiple equivalent wavevectors. 
These configurations would harness the discrete lattice symmetries more effectively and likely stabilize the underlying superfluidity. 
Although a fully self-consistent calculation of these complex crystal phases remains beyond the scope of the current $T$-matrix formalism, our numerical results definitively rule out the single-wavevector FF phase. 
These findings establish a strong tendency toward a stable phase with recovered spatial symmetries, plausibly manifesting as a generalized crystalline superfluid.

\section{Conclusions}

In summary, we have systematically investigated the effects of pairing fluctuations on the stability of the one-plane-wave FF state for unitary ultracold Fermi gases in a 3DOL. 
Our comprehensive theoretical analysis unequivocally reveals that pairing fluctuations definitively destabilize the mean-field assumption. 
By extracting the Cooper pair dispersion along the CA, FD, and BD configurations, we demonstrate that the presumed ordering wavevector $\mathbf{q}$ strictly fails to capture the lowest-energy point. 
The global minimum persistently relocates to alternative momentum coordinates, mathematically dictating an absolute instability across all spatial directions.
To establish the universality of this physical phenomenon, our stability analysis deliberately spans distinct parameter regimes. 
Transitioning from a dilute low-filling regime to a strong lattice regime at a high-filling factor confirms that 
this fluctuation-induced instability remains perfectly resilient against drastic alterations in the Fermi surface topology and the lattice effective mass anisotropy. 
Similarly, increasing the thermal fluctuations fails to heal this fundamental instability, 
with the deepest energy minimum remaining strictly detached from the mean-field prediction even as the temperature approaches $T_\text{c}$. 
This persistent directional shift of the dispersion minimum indicates that the system energetically penalizes the breaking of spatial symmetry inherent to the single-plane-wave ansatz. 
A state supporting spatial modulation such as the LO standing-wave state or more complex crystalline orders is potentially poised to better accommodate discrete lattice symmetries and stabilize the underlying superfluidity. 
Ultimately, by conclusively ruling out the single-wavevector phase, our theoretical framework potentially resolves the scarcity of experimental observations regarding the one-plane-wave FF state. 
Furthermore, these findings steer future quantum simulations and high-resolution imaging techniques toward the detection of multi-wavevector crystalline orders, 
advancing our fundamental understanding of exotic pairing mechanisms in condensed matter physics.

\section{Acknowledgments}

This work was supported by the Innovation Program for Quantum Science and Technology (Grant No. 2021ZD0301904). 

\vspace*{-2ex}

\bibliography{3DOLFF}
\end{document}